\documentclass{jfm}

\usepackage{amsmath,amssymb}
\usepackage{graphicx}
\usepackage{natbib}
\usepackage[colorlinks=true,linkcolor=blue,urlcolor=blue]{hyperref}

\newtheorem{definition}{Definition}
\newtheorem{remark}{Remark}

\title{Objective characterization of finite-time material clustering}
\author{Francisco J. Beron-Vera\aff{1}
  \corresp{\email{fberon@miami.edu}}}
\affiliation{\aff{1}Department of Atmospheric Sciences,
Rosenstiel School of Marine, Atmospheric \& Earth Science,
University of Miami, Miami, FL 33149, USA}

\begin{document}
\maketitle

\begin{abstract}
    Material clustering involves changes in tracer density and in the separations of neighboring particles. We formulate four nested, objective criteria for infinitesimal material elements over a prescribed time interval. They distinguish (i) monotonic shortening in every direction, (ii) shortening in every direction relative to release throughout the interval, (iii) shortening in every direction at the endpoint, and (iv) net volume loss. We express the criteria in terms of strain and finite-time deformation, provide equivalent formulations from release and arrival positions, and relate directional shortening to accumulation around a moving reference trajectory. Applications in atmospheric and oceanic flows illustrate how the hierarchy can be used to characterize contraction within and around rotating material structures.
\end{abstract}

\section{Introduction}

A material patch that stretches into a filament can still lose area and amplify the density of a conserved tracer. We distinguish material clustering from drainage from a fluid layer. \emph{Clustering concerns changes in tracer density and particle separations, while drainage is fluid crossing downward through the base of a specified layer.} This paper develops diagnostics for clustering. In the ocean, surface drifters have been observed to converge into narrow lines along a density front and into compact, nearly point-like clusters \citep{DAsaroEtAl2018}. Density and deformation diagnostics have been used to study tracer clustering and to distinguish regions of convergence and stirring in drifter observations \citep{HuntleyEtAl2015,RypinaEtAl2022}. In the Gulf of Mexico, \citet{BertaEtAl2016} used size-independent shape metrics to quantify drifter-triad elongation toward collinearity. The finite-time criteria below track changes in size and lengths along material directions. In the atmosphere, finite-time Lagrangian deformation has been used to diagnose transport barriers during tropical cyclone intensification \citep{RutherfordEtAl2012}. These settings motivate a common question about the material carrying the tracer: where do initially neighboring trajectories draw together, in which directions, and for how long?

Studies of weakly divergent and random velocity fields have used floating tracers to examine exponential clustering and the effects of the rotational component and temporal correlations on cluster development \citep{KoshelEtAl2019,MeachamBerloff2023}. In turbulent free-surface flow, \citet{BoffettaEtAl2004} used the Lyapunov spectrum to characterize long-time clustering and showed that temporal correlations affect the resulting particle distribution. For a conserved tracer of positive density, negative divergence gives an instantaneous increase in density along a trajectory. The divergence integrated along that trajectory determines the density change since release. Spatial clustering also depends on the initial tracer distribution and on how density amplification varies across trajectories (\S\ref{sec:discussion}).

We use finite-time accumulation around a trajectory for a form of clustering in which nearby particles stay closer to a common moving reference than they were at release. In \S\ref{sec:accumulation}, we relate this definition to the directional criteria and discuss two inertial-particle results that predict where finite-time area contraction is locally strongest. In \S\ref{sec:instantaneous-convergence}, we discuss what instantaneous convergence and finite-time area loss imply for tracer density and accumulation.

For a given time-dependent velocity field $\boldsymbol{u}$, the strain and flow map yield four nested conditions on infinitesimal material elements (\S\ref{sec:clustering-conditions}). The strongest requires monotonic shortening in every direction. The next two conditions require shortening in every direction relative to release, either throughout the interval or at its endpoint. The weakest condition requires only net volume loss. The criteria are objective, meaning that observers in different translating and rotating frames agree on which trajectories satisfy them. The formulation draws on classical differential contraction \citep{LohmillerSlotine1998} and the objective rate-of-strain description of deformation \citep{SerraHaller2016}. The criteria apply in arbitrary spatial dimension, with a metric formulation for flows on Riemannian manifolds (appendix~\ref{app:riemannian}).

\citet{MeachamBerloff2025} study the accumulation of buoyant tracer in quasi-geostrophic coherent structures. They supplement the geostrophic velocity with a potential correction whose divergence is constrained by vortex stretching. Our hierarchy addresses a kinematic question within that problem. Given the corrected velocity, where does the tracer amplify, and where does the material carrying it also contract in every direction? The reciprocal of the flow-map determinant gives the density amplification. The largest principal stretch and the strain history distinguish the geometry and persistence of contraction. The hierarchy can thus be applied to any prescribed advecting velocity. Lagrangian rotating contracting structures (LRCSs) are material regions with elevated accumulated intrinsic rotation that lose area over a finite interval \citep{BeronVera2026LRCS}. In \S\ref{sec:applications}, we compare the regions selected by the four criteria with LRCS boundaries to see where directional contraction occurs within and around the rotating structures.

Tracer density alone leaves some aspects of the velocity undetermined. Directional deformation provides additional information for this inverse problem (\S\ref{sec:inverse}). Section~\ref{sec:conclusions} summarizes what the hierarchy establishes about material clustering.

\section{Finite-time clustering conditions}
\label{sec:clustering-conditions}

We distinguish four levels of finite-time clustering by what they require of infinitesimal material elements. Density amplification measures volume loss, while directional contraction also constrains the lengths of material displacements. Appendix~\ref{app:riemannian} gives the formulation on a Riemannian manifold.

\subsection{Preliminaries}

Let $\Omega\subset\mathbb{R}^n$ be open, with $n\geq 1$, and let $\boldsymbol{u}:\Omega\times[t_0,t_1]\to\mathbb{R}^n$ be continuous with a continuous spatial gradient, where $t_1>t_0$. Write $F_{t_0}^{t}(\boldsymbol{x}_0)$ for the solution at time $t$ of $\dot{\boldsymbol{x}}=\boldsymbol{u}(\boldsymbol{x},t)$ starting at $\boldsymbol{x}(t_0)=\boldsymbol{x}_0$. We consider initial positions for which the flow exists in $\Omega$ throughout $[t_0,t_1]$. Define the deformation gradient by
    \begin{equation}
        \mathsfbi{F}_{t_0}^{t}(\boldsymbol{x}_0)
        :=DF_{t_0}^{t}(\boldsymbol{x}_0).
    \end{equation}
We suppress time indices and spatial arguments when they are clear from context.

Let $A$ be a material patch at release, so it occupies $F_{t_0}^{t}A$ at time $t$. The Jacobian
    \begin{equation}
        J_{t_0}^{t}=\det DF_{t_0}^{t}>0
    \end{equation}
is the ratio of current to initial volume for an infinitesimal material element (area in two dimensions). It is positive because the determinant is continuous in time, never vanishes, and equals one at $t=t_0$. For the whole patch, the change of variables gives
    \begin{equation}
        \operatorname{vol}(F_{t_0}^{t}A)
        =\int_{F_{t_0}^{t}A}d^n\boldsymbol{x}
        =\int_A J_{t_0}^{t}\,d^n\boldsymbol{x}.
    \end{equation}
Here $d^n\boldsymbol{x}:=dx^1\wedge\cdots\wedge dx^n$ is the standard Cartesian volume form. The last integral measures current volume in release coordinates. The pullback expresses this change of variables locally,
    \begin{equation}
        (F_{t_0}^{t})^*d^n\boldsymbol{x}
        =J_{t_0}^{t}\,d^n\boldsymbol{x}.
    \end{equation}
Writing $F=F_{t_0}^{t}$, the pullback of the wedge product is $dF^1\wedge\cdots\wedge dF^n=(\det DF)\,d^n\boldsymbol{x}$ by multilinearity and antisymmetry.
The pushforward expresses release volume in current coordinates. Since the inverse flow map on the current domain is $F_t^{t_0}$,
    \begin{equation}
        (F_{t_0}^{t})_*d^n\boldsymbol{x}
        =(F_t^{t_0})^*d^n\boldsymbol{x}
        =J_t^{t_0}\,d^n\boldsymbol{x}.
    \end{equation}
The chain rule applied to $F_{t_0}^{t}\circ F_t^{t_0}$ gives the identity on the current domain,
    \begin{equation}
        (J_{t_0}^{t}\circ F_t^{t_0})J_t^{t_0}=1.
    \end{equation}
Composing with $F_{t_0}^{t}$ gives the equivalent identity on the initial domain,
    \begin{equation}
        J_t^{t_0}\circ F_{t_0}^{t}=\frac{1}{J_{t_0}^{t}}.
    \end{equation}
Integrating the pushed-forward volume element over the current patch recovers its release volume,
    \begin{equation}
        \operatorname{vol}(A)
        =\int_{F_{t_0}^{t}A}J_t^{t_0}\,d^n\boldsymbol{x}.
    \end{equation}
For $A$ of positive finite volume, the forward change of variables gives the volume ratio as the average of the forward Jacobian over the initial region,
    \begin{equation}
        \frac{\operatorname{vol}(F_{t_0}^{t}A)}{\operatorname{vol}(A)}
        =\frac{1}{\operatorname{vol}(A)}\int_A J_{t_0}^{t}\,d^n\boldsymbol{x}.
    \end{equation}
Thus the region expands if this average exceeds one, in particular if $J_{t_0}^{t}>1$ throughout $A$. Dividing the release volume by $\operatorname{vol}(F_{t_0}^{t}A)$ gives the reciprocal volume ratio as the average of the backward Jacobian over the current region.

Write $\rho_t:=\rho(\cdot,t)$ for the tracer mass per unit volume at time $t$. The tracer mass in $F_{t_0}^{t}A$ equals the tracer mass in $A$ at release,
    \[
        \int_{F_{t_0}^{t}A}\rho_t\,d^n\boldsymbol{x}
        =\int_A\rho_{t_0}\,d^n\boldsymbol{x}.
    \]
The pushforward carries release mass to the current patch, while the pullback recovers the same mass in release coordinates,
    \begin{equation}
        \rho_t\,d^n\boldsymbol{x}
        =(F_{t_0}^{t})_*(\rho_{t_0}\,d^n\boldsymbol{x}),
        \qquad
        (F_{t_0}^{t})^*(\rho_t\,d^n\boldsymbol{x})
        =\rho_{t_0}\,d^n\boldsymbol{x}.
    \end{equation}
Applying the forward and backward Jacobian factors gives the density at current positions and along trajectories, respectively,
    \begin{equation}
        \rho_t=(\rho_{t_0}\circ F_t^{t_0})J_t^{t_0},
        \qquad
        \rho_t\circ F_{t_0}^{t}=\frac{\rho_{t_0}}{J_{t_0}^{t}}.
    \end{equation}
Differentiating the pullback identity and pushing the result forward gives the Eulerian equation $\partial_t\rho + \nabla\cdot\rho\boldsymbol{u} = 0$ (appendix~\ref{app:riemannian}). Each material element carries a fixed tracer mass, so a change in its volume changes the tracer density. For positive initial tracer density, the density at time $t$ exceeds the release value if $J_{t_0}^{t}(\boldsymbol{x}_0)<1$ and is below the release value if $J_{t_0}^{t}(\boldsymbol{x}_0)>1$. \emph{In dimensions $n\geq 2$, a material element can stretch in some directions even as its tracer density rises above the release value.}

A source-free advected scalar $c_t:=c(\cdot,t)$ assigns a value to each material parcel. Evaluating the scalar at a current position amounts to reading its release value at the starting point of that parcel. Evaluating the current scalar along the forward trajectory recovers the release value. In pushforward and pullback notation, respectively,
    \begin{equation}
        c_t=(F_{t_0}^{t})_*c_{t_0}
        =c_{t_0}\circ F_t^{t_0},
        \qquad
        (F_{t_0}^{t})^*c_t
        =c_t\circ F_{t_0}^{t}
        =c_{t_0}.
    \end{equation}
The same argument for an advected scalar gives the Eulerian equation $\partial_t c+\boldsymbol{u}\cdot\nabla c=0$. \emph{The scalar value carried by each parcel stays fixed even when the parcel's volume changes.} The flow can still rearrange the scalar field by bringing parcels with similar values closer together or moving them farther apart.

\subsection{Hierarchy of clustering conditions}

To measure the change in length of infinitesimal material displacements, define the right Cauchy--Green tensor by
    \begin{equation}
        \mathsfbi{C}_{t_0}^{t}(\boldsymbol{x}_0)
        :=\mathsfbi{F}^\top\mathsfbi{F}.
    \end{equation}
For a nonzero initial displacement $\delta\boldsymbol{x}_0$, the ratio of its squared length at time $t$ to its squared length at $t_0$ is
    \begin{equation}
        \frac{\delta\boldsymbol{x}_0^\top
            \mathsfbi{C}_{t_0}^{t}(\boldsymbol{x}_0)\,
            \delta\boldsymbol{x}_0}
        {\delta\boldsymbol{x}_0^\top\delta\boldsymbol{x}_0}.
    \end{equation}
Let $0<\lambda_1\leq\cdots\leq\lambda_n$ be the eigenvalues of this tensor. For a displacement along an eigenvector associated with $\lambda_i$, the squared length ratio is $\lambda_i$. The largest possible ratio over all directions is $\lambda_n=\lambda_{\max}(\mathsfbi{C}_{t_0}^{t}(\boldsymbol{x}_0))$, attained along an eigenvector associated with $\lambda_n$. Thus every nonzero displacement is shorter at time $t$ than at $t_0$ precisely when $\lambda_n<1$.

The volume ratio $J_{t_0}^{t}(\boldsymbol{x}_0)$ is determined by the product of all the eigenvalues:
    \begin{equation}
        J_{t_0}^{t}(\boldsymbol{x}_0)^2
        =\det\mathsfbi{C}_{t_0}^{t}(\boldsymbol{x}_0)
        =\prod_{i=1}^{n}\lambda_i.
    \end{equation}
Shortening in every direction relative to release at $t_1$ therefore implies a net volume loss. A net volume loss can also occur when some directions stretch, provided the product of the eigenvalues at $t_1$ is less than one. These endpoint comparisons allow material displacements to lengthen during the interval.

To determine how material displacements change along a trajectory, define the rate-of-strain tensor by
    \begin{equation}
        \mathsfbi{S}(\boldsymbol{x},t)
        :=\tfrac12\left(
        \nabla\boldsymbol{u}(\boldsymbol{x},t)
        +\nabla\boldsymbol{u}(\boldsymbol{x},t)^\top\right).
    \end{equation}
Along $\boldsymbol{x}(t)=F_{t_0}^{t}(\boldsymbol{x}_0)$, the displacement $\delta\boldsymbol{x}(t)=\mathsfbi{F}\,\delta\boldsymbol{x}_0$ satisfies
    \begin{equation}
        \delta\dot{\boldsymbol{x}}
        =\nabla\boldsymbol{u}\,\delta\boldsymbol{x},
    \end{equation}
where the velocity gradient is evaluated along the trajectory. The squared displacement therefore evolves according to the classical material stretching identity \citep[Eq.~(5)]{SerraHaller2016}
    \begin{equation}
        \label{eq:squared-displacement-rate}
        \frac{d}{dt}\lVert\delta\boldsymbol{x}\rVert^2
        =2\,\delta\boldsymbol{x}^\top
            \mathsfbi{S}(F_{t_0}^{t}(\boldsymbol{x}_0),t)\,\delta\boldsymbol{x}.
    \end{equation}
Since $\mathsfbi{F}$ is invertible, varying the initial displacement $\delta\boldsymbol{x}_0$ spans all current directions. At time $t$, the length derivative is negative in every direction precisely when $\mathsfbi{S}(F_{t_0}^{t}(\boldsymbol{x}_0),t)$ is negative definite. This is the Euclidean differential contraction condition \citep{LohmillerSlotine1998}. A negative-definite strain at that point and time also gives a negative local volume growth rate because its trace is negative. A negative trace alone allows stretching in some directions.

For each initial position $\boldsymbol{x}_0\in\Omega$ whose trajectory exists throughout $[t_0,t_1]$, we consider the following conditions.
\begin{enumerate}
    \item[(i)] \emph{\textbf{Monotonic all-direction contraction.}}
    $\lambda_{\max}\!\left(\mathsfbi{S}(F_{t_0}^{t}(\boldsymbol{x}_0),t)\right)<0$
    for every $t\in[t_0,t_1]$. The strain is negative definite at the position reached by the trajectory at each time $t$. Hence every nonzero material displacement along that trajectory has a strictly negative length derivative throughout the interval.

    \item[(ii)] \emph{\textbf{Persistent all-direction contraction.}}
    $\lambda_{\max}(\mathsfbi{C}_{t_0}^{t}(\boldsymbol{x}_0))<1$
    for every $t\in(t_0,t_1]$. Every nonzero material displacement remains shorter than its initial length, though it may lengthen during part of the interval.

    \item[(iii)] \emph{\textbf{Endpoint all-direction contraction.}}
    $\lambda_{\max}(\mathsfbi{C}_{t_0}^{t_1}(\boldsymbol{x}_0))<1$.
    Every nonzero material displacement is shorter at $t_1$ than at $t_0$, though it may exceed its initial length at intermediate times.

    \item[(iv)] \emph{\textbf{Endpoint density amplification.}}
    $\det\mathsfbi{C}_{t_0}^{t_1}(\boldsymbol{x}_0)<1$.
    The material element has smaller volume at $t_1$ than at $t_0$, so the density of a conserved tracer with positive initial density is higher at $t_1$ along the trajectory. In dimensions $n\geq 2$, contraction in some directions can outweigh stretching in others and yield a net volume loss.
\end{enumerate}

Each condition implies the next,
    \[
        \text{(i)}\ \Longrightarrow\ \text{(ii)}\ \Longrightarrow\ \text{(iii)}\ \Longrightarrow\ \text{(iv)}.
    \]
The converses of the first two implications can fail in every dimension. The converse of the last can fail for $n\geq 2$, while (iii) and (iv) coincide in one dimension.

Conditions (i) and (ii) both concern infinitesimal displacements. They differ in their time reference. Condition (i) requires a negative length derivative at every time along the trajectory, so each displacement is shorter at any later time than at any earlier time. Condition (ii) compares the length at each time $t>t_0$ with its length at the fixed reference time $t_0$. A displacement can therefore lengthen during part of the interval and still satisfy (ii) if it remains shorter than it was at $t_0$.

\begin{remark}[Strain along trajectories and finite-time deformation]\normalfont
Dividing \eqref{eq:squared-displacement-rate} by $2\lVert\delta\boldsymbol{x}\rVert^2$ bounds the logarithmic length derivative above by $\lambda_{\max}(\mathsfbi{S})$. If the integral of this eigenvalue along the trajectory from $t_0$ to $t_1$ is negative, every infinitesimal displacement ends shorter than at release and (iii) holds. Since $\operatorname{tr}\mathsfbi{S}=\nabla\cdot\boldsymbol{u}$, the integral of the trace along the trajectory gives the exact logarithmic volume change. Criterion~(iv) holds if and only if this integral is negative.
\end{remark}

At every level, the ratio
    \begin{equation}
        \sqrt{\frac{\lambda_{\max}(\mathsfbi{C})}
                    {\lambda_{\min}(\mathsfbi{C})}}
    \end{equation}
is the aspect ratio of the ellipsoid obtained by deforming an initially spherical infinitesimal element. In two dimensions this is the stretch of \citet[Eq.~(12)]{HuntleyEtAl2015}. It measures anisotropy of deformation and provides a local diagnostic of filamentation.

The four conditions and the aspect ratio are objective, in the sense of frame indifference \citep[chap.~3]{Haller2023}. Under a time-dependent rigid change of coordinates, the rate-of-strain tensor $\mathsfbi{S}$ transforms by orthogonal similarity \citep[Eq.~(3)]{SerraHaller2016}. Its eigenvalues are preserved. The eigenvalues of the right Cauchy--Green tensor are likewise preserved because rigid changes of frame preserve the initial and final lengths of material displacements. The volume ratio is also invariant, since it is the square root of the determinant of the right Cauchy--Green tensor. Observers therefore agree on the level satisfied by each trajectory. Appendix~\ref{app:time-reparametrization} shows that the four criteria are also invariant under a common change of time with positive derivative and corresponding interval endpoints. A trajectory-dependent change of time can change which criteria hold.

\begin{remark}[Dilation and stretch]\label{rem:dilation}\normalfont
\citet[Eqs.~(18)--(19)]{HuntleyEtAl2015} use divergence integrated along particle trajectories to diagnose finite-time area change. They call the area ratio $J_{t_0}^{t_1}$ of an infinitesimal planar material element its dilation. The integrated divergence gives the logarithm of this ratio,
    \begin{equation}
        \int_{t_0}^{t_1}
            \nabla\cdot\boldsymbol{u}(F_{t_0}^{t}(\boldsymbol{x}_0),t)\,dt
        =\log J_{t_0}^{t_1}(\boldsymbol{x}_0).
    \end{equation}
Dividing by $t_1-t_0$ gives their dilation rate, the mean divergence along the trajectory. \citet[Eq.~(4.1)]{MeachamBerloff2025} call this mean divergence dilation and express the concentration amplification as the exponential of the negative integral, equivalently $1/J_{t_0}^{t_1}$. In $\mathbb{R}^n$, the same integral gives the logarithmic volume change. Instantaneous divergence gives the local rate of logarithmic volume change, whereas its trajectory integral determines the net change over the interval. A negative integral is equivalent to endpoint density amplification (iv) where the initial density is positive. Along the trajectory from an initial position satisfying (i), the divergence is negative throughout the interval because $\nabla\cdot\boldsymbol{u}=\operatorname{tr}\mathsfbi{S}$. The integral can also be negative when the divergence is positive during part of the interval or when a material direction stretches.

In two dimensions, \citet[Eqs.~(13)--(16)]{HuntleyEtAl2015} write the largest finite-time Lyapunov exponent (FTLE) as $(\Delta+R)/2$, where $\Delta$ is the dilation rate and $R$ is the logarithm of the aspect ratio divided by the elapsed time. In $n$ dimensions, write $T=t_1-t_0$, $J=J_{t_0}^{t_1}$ and $\sigma_{\max}=\lambda_{\max}(\mathsfbi{C}_{t_0}^{t_1})^{1/2}$. With $\Delta=T^{-1}\log J$, the decomposition becomes
    \begin{equation}
        \mathrm{FTLE}
        =\frac{\log\sigma_{\max}}{T}
        =\frac{\Delta}{n}+\frac{1}{T}\log\!\left(\frac{\sigma_{\max}}{J^{1/n}}\right).
    \end{equation}
The factor $J^{1/n}$ is the uniform linear scaling that gives the observed volume ratio. Dividing each principal stretch by this factor gives stretches with product one. In two dimensions, $J$ is the product of the two principal stretches, so the last term is $R/2$. Condition (iii) requires the FTLE to be negative, while (iv) requires $\Delta<0$.
\end{remark}

\subsection{Material clusters and contraction bounds}

The initial positions satisfying (i) form the monotonic contraction set
    \begin{equation}
        P
        =\left\{\boldsymbol{x}_0\in\Omega:
        \lambda_{\max}\!\left(\mathsfbi{S}(F_{t_0}^{t}(\boldsymbol{x}_0),t)\right)<0
        \ \text{for all }t\in[t_0,t_1]\right\},
    \end{equation}
where the set is restricted to initial positions for which the flow exists throughout the interval. Continuity of the strain along trajectories and compactness of the time interval make $P$ open in the domain of initial conditions. Each connected component $K$ defines a candidate cluster with material image $K_t=F_{t_0}^{t}(K)$.

Suppose that for every $\boldsymbol{x}_0\in K$ and $t\in[t_0,t_1]$, the largest eigenvalue of $\mathsfbi{S}(F_{t_0}^{t}(\boldsymbol{x}_0),t)$ is at most $-\kappa(t)$, where $\kappa(t)\geq 0$ is integrable. The differential contraction estimate \citep{LohmillerSlotine1998} bounds the ratio of tangent lengths at times $t$ and $s$ by $\exp(-\smash{\int_s^t}\kappa(r)\,dr)$. Integrating along material curves gives the same bound for their lengths. Taking the infimum over paths joining the two particles within $K_s$ gives, for any $\boldsymbol{x}_0,\boldsymbol{y}_0\in K$ and $t_0\leq s\leq t\leq t_1$,
    \begin{equation}
        d_{K_t}(F_{t_0}^{t}(\boldsymbol{x}_0),F_{t_0}^{t}(\boldsymbol{y}_0))
        \leq
        \exp\!\left(-\int_s^t\kappa(r)\,dr\right)
        d_{K_s}(F_{t_0}^{s}(\boldsymbol{x}_0),F_{t_0}^{s}(\boldsymbol{y}_0)),
    \end{equation}
where $d_{K_t}$ is the intrinsic path distance in $K_t$. The bound is uniform over all pairs, so the same factor bounds the intrinsic diameter of the cluster at time $t$ relative to its diameter at time $s$, provided the latter is finite. A positive constant $\kappa$ gives uniform exponential contraction. If $K_s$ is convex, the same bound applies to the Euclidean separation of every pair.

Condition (iii) also gives a bound on net contraction of a material region. If $\lambda_{\max}(\mathsfbi{C}_{t_0}^{t_1}(\boldsymbol{x}_0))\leq q^2$ throughout a connected open initial region, with $0<q<1$, every material curve in that region has final length at most $q$ times its initial length. The same factor bounds the final intrinsic separation of every pair relative to its initial separation, and bounds the intrinsic diameter when finite.

\subsection{Forward and backward integration}

Conditions (i)--(iv) always describe deformation in forward physical time, with release at $t_0$ and observation at $t_1>t_0$. Forward integration identifies qualifying release positions at $t_0$. Backward integration reconstructs the same deformation histories from their arrival positions at $t_1$. In terms of the backward flow map from an arrival position $\boldsymbol{x}_1$ at $t_1$, the conditions are
\begin{enumerate}
    \item[(i)] $\lambda_{\max}\!\left(\mathsfbi{S}(F_{t_1}^{t}(\boldsymbol{x}_1),t)\right)<0$ for every $t_0\leq t\leq t_1$.
    \item[(ii)] $\mathsfbi{C}_{t_1}^{t}(\boldsymbol{x}_1)\prec\mathsfbi{C}_{t_1}^{t_0}(\boldsymbol{x}_1)$ for every $t_0<t\leq t_1$.
    \item[(iii)] $\lambda_{\min}\!\left(\mathsfbi{C}_{t_1}^{t_0}(\boldsymbol{x}_1)\right)>1$.
    \item[(iv)] $\det\mathsfbi{C}_{t_1}^{t_0}(\boldsymbol{x}_1)>1$.
\end{enumerate}

For (i), the strain of the physical velocity field is evaluated along the reconstructed trajectory, so negative definiteness means that every nonzero material displacement shortens as physical time increases from $t_0$ to $t_1$. When integrating backward using $\tau=t_1-t$, the length derivative changes sign, $d\lVert\delta\boldsymbol{x}\rVert/d\tau=-d\lVert\delta\boldsymbol{x}\rVert/dt>0$, so every such displacement lengthens as the trajectory is traced backward.

In (ii), $\prec$ denotes the strict Loewner order, so the tensor on the right minus the tensor on the left is positive definite. Equivalently, (ii) requires
    \begin{equation}
        \label{eq:backward-release-comparison}
        \lambda_{\min}\!\left(
            \mathsfbi{C}_{t_1}^{t_0}(\boldsymbol{x}_1)
            -\mathsfbi{C}_{t_1}^{t}(\boldsymbol{x}_1)
        \right)>0
        \qquad\text{for every }t_0<t\leq t_1.
    \end{equation}

Both tensors act on the same displacement at arrival, so their quadratic-form difference is its squared length at release minus its squared length at time $t$.

\begin{remark}[Reference time in the backward formulation]\normalfont
Requiring $\lambda_{\min}(\mathsfbi{C}_{t_1}^{t})>1$ for every $t\in[t_0,t_1)$ would make each displacement shortest at arrival. This endpoint reference allows a displacement to exceed its release length at an intermediate time. The forward-time criterion~(ii) requires each displacement to be longest at release.
\end{remark}

At the endpoints, inverting the flow map reciprocates the principal stretches and the volume ratio. Thus (iii) and (iv) appear as backward expansion in every direction and backward volume increase, respectively.

\section{Finite-time accumulation around trajectories}
\label{sec:accumulation}

We define accumulation by comparing each neighboring particle's distance from a moving reference trajectory with its distance at release.

\begin{definition}[Finite-time accumulation]
\label{def:finite-time-accumulation}
Let $\boldsymbol{x}_{\rm ref}(t)$ be a trajectory of the advecting velocity. Particles accumulate around $\boldsymbol{x}_{\rm ref}(t)$ over $[t_0,t_1]$ if there is a neighborhood of $\boldsymbol{x}_{\rm ref}(t_0)$ such that every trajectory $\boldsymbol{x}(t)$ released in that neighborhood, distinct from the reference trajectory, satisfies
    \begin{equation}
        \lvert\boldsymbol{x}(t)-\boldsymbol{x}_{\rm ref}(t)\rvert
        < \lvert\boldsymbol{x}(t_0)-\boldsymbol{x}_{\rm ref}(t_0)\rvert
        \qquad \text{for all } t\in(t_0,t_1].
    \end{equation}
\end{definition}

The extension to a Riemannian manifold is given in appendix~\ref{app:riemannian}.

Condition~(ii) makes the same comparison for infinitesimal displacements. It tests the linearized flow along the reference trajectory. The definition requires the distance inequality at finite separations in a single neighborhood for the entire interval. Condition~(i) requires instantaneous shortening in every direction throughout the interval. A uniform negative strain bound in a neighborhood of the reference trajectory gives a contraction rate for nearby particles. Condition~(iii) tests infinitesimal shortening in every direction at the endpoint. Condition~(iv) tests net volume contraction from release to observation through $J_{t_0}^{t_1}<1$. An expanding principal direction is compatible with this volume loss. Along that direction, particles released sufficiently close to the reference can end farther from it than they were at release.

An example of inward motion over finite distances appears in the simulations of \citet[figure~7]{BeronVeraEtAl2015}. Submerged light and heavy particles start at the same point on the boundary of a translating anticyclonic Agulhas ring. The heavy particle loops into the ring and the light particle moves away in simulations with both the Maxey--Riley equation \citep{MaxeyRiley1983} adapted to a rotating frame and its reduced inertial form. For sufficiently small particle Stokes numbers, the reduced inertial equation describes the long-time motion after the initial velocity transient has decayed. It is a first-order equation for particle position obtained by restricting the dynamics to an attracting slow manifold, on which particle velocity is determined by position and time \citep{Fenichel1979,HallerSapsis2008}. Distance to a specified center trajectory, measured at common times, quantifies that approach.

In a flow where material gains density over a prescribed interval, one can ask where the gain is locally strongest. By continuity, a release position with $J_{t_0}^{t_1}<1$ has a neighborhood of trajectories satisfying criterion~(iv). A strict local minimum of $J_{t_0}^{t_1}$ below one singles out a trajectory of locally maximal density amplification. Its endpoint is a local maximum of final tracer density for uniform initial density. Several such minima can occur, and their locations can depend on the interval.

For planar flows, the Lagrangian-averaged vorticity deviation (LAVD) is the time integral, along a fluid trajectory, of the absolute difference between local vorticity and its instantaneous spatial mean \citep[equation~(7.1)]{HallerEtAl2016}. Since scalar vorticity is twice the local angular velocity, half of LAVD gives the accumulated intrinsic rotation angle relative to the mean rotation.

\citet[theorem~2 and appendix~C]{HallerEtAl2016} identify a locally strongest attracting trajectory in the sense of finite-time area contraction. For submerged particles they use the reduced Maxey--Riley dynamics in a rotating frame. To leading order, the logarithm of the inertial flow-map determinant depends on the signed vorticity integral along the corresponding fluid trajectory. Under the theorem's hypotheses, the vorticity deviation has a fixed sign along the relevant trajectories, so its signed integral is LAVD multiplied by that sign. The spatial mean contributes a term independent of the release position. On the attracting branch, the coefficient of LAVD in $\log J$ is negative, so a nondegenerate LAVD maximum predicts a nearby minimum of the inertial area ratio.

The Beron-Vera--Olascoaga--Miron (BOM) framework extends the Maxey--Riley equation to account for interaction with both air and water. \citet[section~V\,A]{BeronVeraEtAl2019} used the reduced BOM velocity to establish finite-time attraction near the centre of a quasigeostrophic anticyclone under weak winds. \citet[theorem~2 and equation~(68)]{BeronVera2021} reviews this result and formalizes it in terms of finite-time area contraction. In both models the leading-order particle dynamics predict a local minimum of the finite-time area ratio over the chosen interval.

These predictions give a moving reference near which to test for accumulation. The determinant compares area changes among nearby releases. The directional criteria quantify infinitesimal shortening around the predicted trajectory, and the distances of individual particles to that trajectory quantify their approach at finite separations.

\section{Applications}
\label{sec:applications}

We use three Lagrangian rotating contracting structures (LRCSs) from \citet{BeronVera2026LRCS} as reference regions in atmospheric and oceanic flows. The structures enclose material with elevated LAVD and lose area as a whole over the integration interval. The cases use 850~hPa winds during Hurricane Irma from ERA5, the fifth-generation reanalysis of the European Centre for Medium-Range Weather Forecasts (ECMWF) \citep{HersbachEtAl2020}. The ocean cases use a submesoscale Gulf of Mexico flow from the Navy Coastal Ocean Model (NCOM) \citep{JacobsEtAl2014} and a BOM particle velocity constructed from gridded AVISO altimetry in the Gulf Stream \citep{LeTraonEtAl1998}. We use the local Cartesian coordinates and map limits of figures~2--4 in \citet{BeronVera2026LRCS}. The integration windows are 36~h, 10~days and 30~days, respectively. We integrate trajectories with fixed steps of $1/60$, $1/12$ and $1/2$~h, respectively, and evaluate (i) and (ii) at the step times.

\begin{figure}
    \centering
    \includegraphics[width=\linewidth,height=.82\textheight,keepaspectratio]{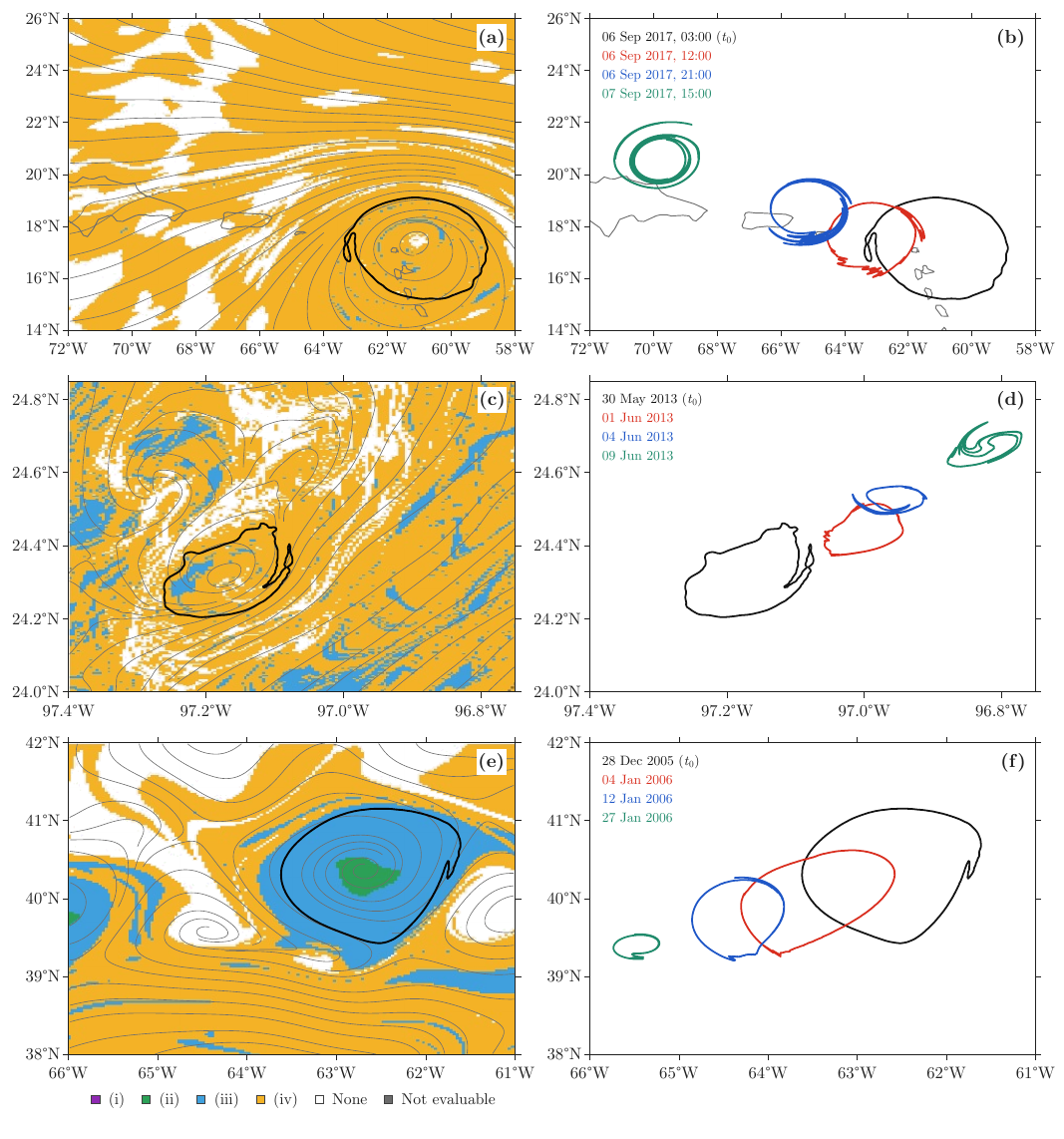}
    \caption{Finite-time clustering in the release domains of the LRCSs identified by \citet{BeronVera2026LRCS}. The rows show Hurricane Irma (a,b), the submesoscale NCOM Gulf of Mexico flow (c,d) and the AVISO+BOM Gulf Stream flow (e,f). Left panels show the most restrictive criterion satisfied at each release point, instantaneous streamlines at $t_0$ and the initial LRCS outlines in black. The colors for (i)--(iv) together give the set satisfying (iv), those for (i)--(iii) give the set satisfying (iii), and those for (i)--(ii) give the set satisfying (ii). White denotes evaluated trajectories satisfying none of the criteria, and gray denotes release points without a classification. Right panels show the evolution of the LRCS outlines from \citet{BeronVera2026LRCS}. OpenAI Codex assisted with formatting the existing classification maps.}
    \label{fig:applications}
\end{figure}

Figure~\ref{fig:applications} classifies release positions at $t_0$ over each map domain. The LRCS outline at release provides a reference for comparing contraction within the structure with that in the surrounding flow. In particular, a region can lose area overall while some of its material elements expand.

In the Irma and NCOM domains, area loss under (iv) is widespread within and beyond the LRCS boundaries (figure~\ref{fig:applications}(a,c)). Endpoint shortening in every direction under (iii) is confined to narrower bands and isolated regions. Within the Irma LRCS, approximately $98\%$ of the initial area satisfies (iv) and $3\%$ satisfies (iii). The corresponding fractions within the NCOM LRCS are $96\%$ and $13\%$.

In Irma, a portion of the release region near the eye satisfies none of the criteria. One possibility is that the contrast with the surrounding contraction bands reflects a change in the horizontal deformation sampled by trajectories near the eye and eyewall. Testing this interpretation would require locating the eyewall independently and following its evolution relative to those trajectories. Within the Irma release domain, almost all sampled trajectories satisfying (iii) already had a largest principal stretch of at least one at the first evaluation after release. No release point satisfied (ii) at the original step or at the two finer steps of $1/120$ and $1/240$~h.

In the Gulf Stream example, the BOM calculation yields a compact core satisfying (ii) within a broader region satisfying (iii) that extends beyond the reference LRCS boundary at release (figure~\ref{fig:applications}(e)). Criterion (iv) identifies additional regions farther away. The sampled release trajectories in all three cases fail to meet the strict strain condition (i).

\begin{figure}
    \centering
    \includegraphics[width=\linewidth,height=.81\textheight,keepaspectratio]{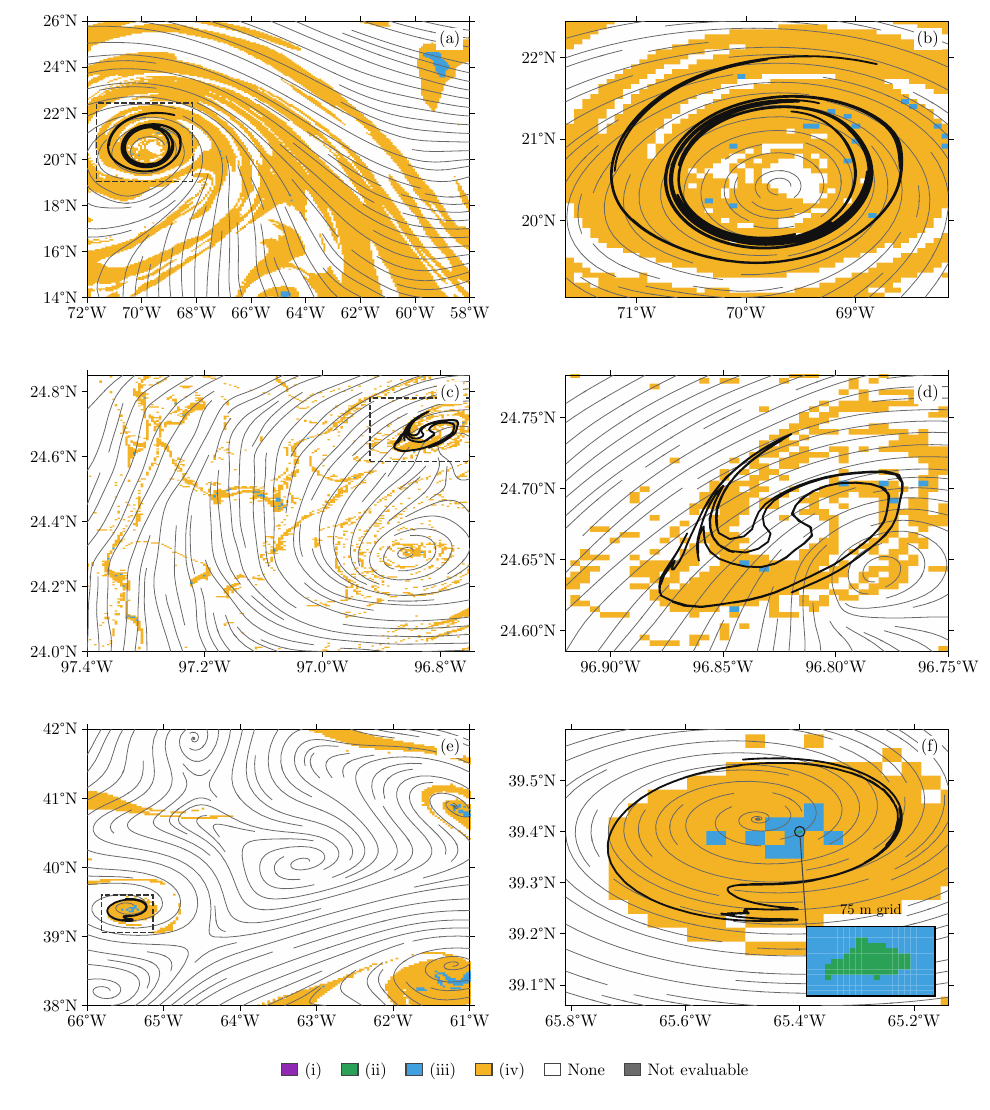}
    \caption{Arrival locations of material satisfying the forward-time clustering criteria for Hurricane Irma (a,b), the submesoscale NCOM Gulf of Mexico flow (c,d), and the AVISO+BOM Gulf Stream flow (e,f). The left column shows the full domains and the right column enlarges the dashed boxes around the final LRCS outlines. Colors identify the most restrictive criterion satisfied by trajectories sampled at $t_1$ and integrated backward to $t_0$. White denotes trajectories satisfying none of the criteria. Thin gray curves show instantaneous streamlines at $t_1$, and black curves show the final LRCS outlines from \citet{BeronVera2026LRCS}. The inset in (f) shows the targeted 75~m arrival grid at the circled location using the same colors. OpenAI Codex assisted with plotting the saved arrival classifications.}
    \label{fig:arrivals}
\end{figure}

For the arrival maps (figure~\ref{fig:arrivals}), we seed the same geographic domains at $t_1$ and integrate backward to $t_0$. The left column shows the full arrival grids, and the right column shows the classifications near the final LRCS outlines. In both columns, the criteria refer to forward-time deformation from release to arrival. In particular, arrival locations satisfying (iv) have backward volume ratio $J_{t_1}^{t_0}>1$, the reciprocal of the forward ratio at the corresponding release position.

The enlarged arrival maps show endpoint shortening in every direction, criterion~(iii), both inside and outside the final LRCS outlines in all three cases (figure~\ref{fig:arrivals}(b,d,f)). On the full-domain Irma, NCOM and Gulf Stream arrival grids, respectively, $46.8\%$, $10.5\%$ and $9.1\%$ of the sampled points satisfy (iv), including $0.42\%$, $0.19\%$ and $0.46\%$ satisfying (iii).

In the Gulf Stream, backward integration from the endpoints of the release trajectories that satisfy (ii) recovers the same classification. The corresponding arrival locations lie mainly in a compact core between nodes of the full-domain arrival grid, which samples no trajectory satisfying (ii). The targeted 75~m grid resolves the core (figure~\ref{fig:arrivals}(f), inset). At the green points in the inset, both principal stretches stay below one at every sampled time after release. \citet[figure~4]{BeronVera2026LRCS} illustrate inward motion over finite distances in the Gulf Stream through the winding of a transverse material segment.

Under its quasigeostrophic and weak-wind hypotheses, the BOM theorem predicts a local minimum of the inertial area ratio $J_{t_0}^{t_1}$ below one near the fluid trajectory issuing from the anticyclonic vortex's LAVD maximum \citep[theorem~2 and equation~(68)]{BeronVera2021}. The prediction concerns where endpoint area contraction is locally strongest. Condition~(ii) gives complementary information about the directions and history of contraction. To establish that both results apply to the same trajectory, one would locate the corresponding minimum of $J_{t_0}^{t_1}$ for the particle velocity and evaluate (ii) along that trajectory.

\section{Discussion}
\label{sec:discussion}

\subsection{Instantaneous convergence and tracer density}
\label{sec:instantaneous-convergence}

In oceanic cold filaments, \citet[figure~3]{McWilliamsEtAl2009} show a secondary circulation that carries near-surface water toward the filament axis and downward beneath it. Floating particles that remain near the surface can gather along the filament. Negative horizontal divergence identifies instantaneous area contraction and leaves drainage undetermined. Drainage requires downward transport across the layer base.

Along a trajectory, $\nabla\cdot\boldsymbol{u}=d\log J_{t_0}^{t}/dt$. Negative divergence throughout the interval gives monotonic volume contraction, while (iv) requires a negative integral from release to observation (remark~\ref{rem:dilation}). Criterion~(i) implies negative divergence throughout the interval. A negative divergence still allows some directions to stretch.

For a conserved tracer with positive initial density, the amplification factor is $1/J_{t_0}^{t_1}$. Concentration relative to the surroundings also depends on the initial density distribution and on how amplification varies across trajectories. In a Gulf of Mexico simulation, \citet[figures~9 and~10]{HuntleyEtAl2015} found that particle concentration correlated more strongly with trajectory-averaged divergence ($-0.57$) than with instantaneous divergence at observation ($-0.09$).

\subsection{Interpreting contraction in rotating structures}

A concentration threshold locates material with high tracer density \citep{MeachamBerloff2025}. The hierarchy adds information about how that material deformed. In Irma and NCOM, net area loss within the rotating structures is much more widespread than endpoint shortening in every direction. In the Gulf Stream, requiring shortening to persist relative to release isolates a compact core within the broader region of endpoint shortening. Establishing accumulation at finite separations calls for distances to a moving reference trajectory (\S\ref{sec:accumulation}).

\subsection{Outlook}
\label{sec:inverse}

\emph{Two flows can produce the same tracer-density evolution while deforming material differently}. The continuity equation constrains the divergence of the tracer mass flux $\rho\boldsymbol{u}$. Where $\rho>0$, adding a divergence-free contribution to that flux can change the velocity and its deformation while preserving the density evolution.

A restricted inversion could correct a background velocity $\boldsymbol{u}_b$ by $\nabla\phi$. For time-resolved tracer density $\rho$, the potential satisfies $\nabla\cdot\rho\nabla\phi = -\partial_t\rho - \nabla\cdot\rho\boldsymbol{u}_b$. On a smooth bounded connected domain, with $\rho$ bounded away from zero and compatible normal tracer flux prescribed, this determines $\phi$ up to a spatial constant. Future work could test the inferred directional deformation against independent drifter observations \citep{GoncalvesEtAl2019,BerlinghieriEtAl2023}.

A second extension would compare clustering with drainage in oceanic and atmospheric layers. Three-dimensional trajectories would locate downward crossings of the layer base, and the signed mass flux through that interface would quantify net drainage.

Observations of turbulent cumulus clouds show scale-dependent droplet clustering \citep{KostinskiShaw2001}. Where a smooth effective velocity describes droplet motion, the hierarchy could complement spatial clustering statistics by relating changes in droplet number density to the geometry and history of deformation along trajectories.

\section{Conclusions}
\label{sec:conclusions}

The hierarchy gives a kinematic interpretation of tracer density amplification for a prescribed velocity field. The reciprocal of the volume ratio gives the density amplification factor along a trajectory for a conserved tracer with positive initial density. The principal stretches determine whether the material also shortens in every direction and stays shorter than at release. The strain history tests the stronger condition of monotonic shortening. The equivalent release and arrival formulations allow these questions to be asked of material identified at either end of the interval.

A region of high tracer concentration may reflect the initial distribution as well as subsequent amplification. To establish accumulation at finite separations, one compares particle distances to a moving reference trajectory with their release values. Drainage from a fluid layer is a separate transport question and is diagnosed from downward crossings of the layer base.

\section*{Acknowledgements}

I thank George Haller for raising the question of how a change of time along trajectories affects the clustering criteria (appendix~\ref{app:time-reparametrization}). I thank Brian Mapes for suggesting the discussion of the inverse problem in \S\ref{sec:inverse}. I thank Tamay \smash{{\"O}zg{\"o}kmen} for helpful discussions and for pointing me to relevant references.

I used OpenAI Codex (GPT-6, \url{https://openai.com/codex/}) in December 2026 to draft and revise portions of the manuscript and to assist with \LaTeX{} and figure preparation. For the figures and graphical abstract, Codex assisted with plotting and formatting using the existing figures and saved numerical classifications described in this paper.

\section*{Funding}

This work received no funding.

\section*{Declaration of interests}

The author reports no conflicts of interest.

\section*{Data availability statement}

The data sources are described in \citet{BeronVera2026LRCS}. The gridded multimission altimetry products used for the Gulf Stream example were produced by SSALTO/DUACS and distributed by AVISO with support from CNES (\url{https://www.aviso.altimetry.fr/}). The Hurricane Irma winds are from the ECMWF ERA5 reanalysis \citep{HersbachEtAl2020} (\url{https://www.ecmwf.int/en/forecasts/dataset/ecmwf-reanalysis-v5}). The high-resolution Navy Coastal Ocean Model (NCOM) velocity fields used for the Gulf of Mexico example are available from the author upon reasonable request. A comparable Gulf of Mexico NCOM simulation is publicly available at \url{https://doi.org/10.7266/N7KH0K8G}. The reference LRCSs were detected using \texttt{LRCS.jl} (\url{https://github.com/fberonvera/LRCS.jl}).

\appendix
\section{Evaluating the criteria on a Riemannian manifold}
\label{app:riemannian}

Let $(M,g)$ be an $m$-dimensional Riemannian manifold, let $\Omega\subset M$ be open, and let $F_{t_0}^{t}$ be the flow of a time-dependent tangent velocity field $u$. On $(M,g)$, definition~\ref{def:finite-time-accumulation} applies with Euclidean distance replaced by the Riemannian distance induced by $g$. The neighborhood condition and the comparison with the release distance carry over directly.

For an advected tensor field $a_t=a(\cdot,t)$,
    \[
        (F_{t_0}^{t})_*a_{t_0}=a_t,
        \qquad (F_{t_0}^{t})^*a_t=a_{t_0}.
    \]
Since $a_{t_0}$ is independent of $t$, the Lie derivative formula gives an equation on the release domain,
    \[
        0=\frac{d}{dt}\bigl((F_{t_0}^{t})^*a_t\bigr)
         =(F_{t_0}^{t})^*
          \bigl(\partial_t a_t+\pounds_{u(\cdot,t)}a_t\bigr).
    \]
Here $\pounds_{u(\cdot,t)}$ is the Lie derivative, defined by differentiating the short-time pullback $(F_t^{t+h})^*$ of a fixed tensor field at $h=0$ \citep{MarsdenRatiu1999}. Pushing both sides forward by $F_{t_0}^{t}$ gives the equation on the current domain,
    \[
        \partial_t a_t+\pounds_{u(\cdot,t)}a_t=0,
    \]
because $(F_{t_0}^{t})_*=(F_t^{t_0})^*$ and the pushforward undoes the pullback.

Writing $u=\boldsymbol{u}\cdot\nabla$ in coordinates, an advected scalar $a_t=c_t\in\mathcal{F}(M)$ satisfies $\partial_t c_t+\boldsymbol{u}\cdot\nabla c_t=0$. An advected density $a_t=\rho_t\mu\in\operatorname{Den}(M)$ satisfies $(\partial_t\rho_t+\operatorname{div}_{\mu}\rho_t u)\mu=0$, where $\operatorname{div}_{\mu}$ is divergence with respect to the Riemannian volume measure $\mu$. In Cartesian coordinates, this reads $(\partial_t\rho_t+\nabla\cdot\rho_t\boldsymbol{u})\mu=0$.

In a chart $\chi:U\to V\subset\mathbb{R}^m$, write $x:=\chi(p)$ and let $\mathsfbi{G}(x)$ be the matrix of $g$ in the coordinate basis. If $\iota:M\hookrightarrow\mathbb{R}^n$ is a smooth embedding and $g$ is the induced metric, the local parametrization $\phi:=\iota\circ\chi^{-1}$ \citep{AndradeCantoEtAl2026Erratum} gives
    \begin{equation}
        \mathsfbi{G}(x)
        =\nabla\phi(x)^\top\nabla\phi(x),
    \end{equation}
where $\nabla\phi(x)$ is the coordinate Jacobian of $\phi$. For a prescribed metric, one uses its coordinate matrix directly.

Let $p_0$ be the initial point and $p(t):=F_{t_0}^{t}(p_0)$ the point reached at time $t$. Write $x_0$ and $x(t)$ for their coordinates in the respective charts, which may differ at the two points. Let $\mathsfbi{F}$ be the coordinate Jacobian of the flow map between these charts at $x_0$. The pulled-back metric $c:=(F_{t_0}^{t})^*g$ has coordinate matrix
    \begin{equation}
        \mathsfbi{C}(x_0)
        =\mathsfbi{F}^\top
         \mathsfbi{G}(x(t))\mathsfbi{F}.
    \end{equation}
A symmetric bilinear form with matrix $\mathsfbi{B}$ defines an operator with matrix $\mathsfbi{G}^{-1}\mathsfbi{B}$: pairing this operator with the metric recovers the original form. The operator is self-adjoint with respect to $g$, so its eigenvectors can be chosen $g$-orthonormal. Thus the squared principal stretches are the eigenvalues of $\mathsfbi{G}(x_0)^{-1}\mathsfbi{C}(x_0)$, with principal directions orthonormal in the metric at release \citep[\emph{e.g.}][]{Karrasch2015,AndradeCantoEtAl2025}.

Let $d_0\in T_{p_0}M$ be an infinitesimal material displacement and $d(t)\in T_{p(t)}M$ its image under the tangent map of $F_{t_0}^{t}$. Write $d:=d(t)$ at the current point and use the same symbol for its coordinate column. Define the strain bilinear form $s_t:=\tfrac12\pounds_{u(\cdot,t)}g$.\footnote{\begin{minipage}[t]{0.94\linewidth}\footnotesize By the definition of pullback,
    \[
        |d(t)|_g^2
        =g_{p(t)}(d(t),d(t))
        =\bigl((F_{t_0}^{t})^*g\bigr)_{p_0}(d_0,d_0).
    \]
    To differentiate at time $t$, use $\smash{\frac{d}{dt}}f(t)=\smash{\left.\frac{d}{dh}\right|_{h=0}}f(t+h)$. Hold $p_0$ and $d_0$ fixed and write $\smash{F_{t_0}^{t+h}=F_t^{t+h}\circ F_{t_0}^{t}}$. Pullback reverses the order of composition, so $\smash{(F_{t_0}^{t})^*}$ is fixed as $h$ varies. Differentiating the short-time pullback $\smash{(F_t^{t+h})^*g}$ at $h=0$ gives $\smash{\pounds_{u(\cdot,t)}g}$. Hence
    \[
        \begin{aligned}
        \frac{d}{dt}|d(t)|_g^2
        &=\bigl((F_{t_0}^{t})^*\pounds_{u(\cdot,t)}g\bigr)_{p_0}(d_0,d_0)\\
        &=(\pounds_{u(\cdot,t)}g)_{p(t)}(d(t),d(t)).
        \end{aligned}
    \]
    The last step applies the same pullback rule to the Lie derivative. For a local extension of $d$, the identity $(\pounds_u g)(d,d)=u[g(d,d)]-2g([u,d],d)$ gives the coordinate formula when evaluated at $p(t)$ with $u$ fixed at time $t$. The derivatives of the extension cancel.\end{minipage}}

Let $\boldsymbol{u}(x,t)$ denote the column of coefficients of $u$ in the coordinate basis. The coordinate matrix of $s_t$ is
    \begin{equation}
        \mathsfbi{S}(x,t)
        =\tfrac12\left(
            (\boldsymbol{u}\cdot\nabla)\mathsfbi{G}
            +(\nabla\boldsymbol{u})^\top\mathsfbi{G}
            +\mathsfbi{G}\nabla\boldsymbol{u}
        \right),
    \end{equation}
where $\nabla$ denotes ordinary coordinate differentiation. In particular,
    \begin{equation}
        (\pounds_{u(\cdot,t)}g)_{p(t)}(d,d)
        =2d^\top\mathsfbi{S}(x(t),t)d.
    \end{equation}
For the Euclidean metric $g=e$ in Cartesian coordinates, $\mathsfbi{G}=\mathsfbi{I}$ and $\mathsfbi{S}=\tfrac12(\nabla\boldsymbol{u}+(\nabla\boldsymbol{u})^\top)$. The strain eigenvalues along the trajectory are those of $\mathsfbi{G}(x(t))^{-1}\mathsfbi{S}(x(t),t)$, with strain directions orthonormal in the metric at the current position.

Define the volume ratio $J_{t_0}^{t}$ geometrically by
    \begin{equation}
        (F_{t_0}^{t})^*\mu =: J_{t_0}^{t}\,\mu.
    \end{equation}
The coordinate formula for the squared volume ratio is
    \begin{equation}
        \bigl(J_{t_0}^{t}(p_0)\bigr)^2
        =\det\!\left(\mathsfbi{G}(x_0)^{-1}
                     \mathsfbi{C}(x_0)\right).
    \end{equation}
These formulas give the largest strain eigenvalue for (i), the largest squared principal stretch for (ii) and (iii), and the volume ratio for (iv). The material-curve bounds use lengths measured by $g$ and intrinsic path distances within the evolving cluster.

\section{Changes of time}
\label{app:time-reparametrization}

A change of time tests a different invariance from frame indifference. The volume of a material patch at a given time is measured using the positions of all its particles at that same time. A common increasing clock preserves the oriented paths and simultaneity across trajectories. A clock whose rate varies with position can change which events are simultaneous while preserving the oriented paths.

\subsection{A common clock}
Let $t=\theta(\tau)$, where $\theta$ is continuously differentiable and $\theta'>0$, and put $t_i=\theta(\tau_i)$ for $i=0,1$. Every trajectory uses the same function $\theta$. The velocity in the new time is $\widetilde{\boldsymbol{u}}(\boldsymbol{x},\tau)=\theta'(\tau)\boldsymbol{u}(\boldsymbol{x},\theta(\tau))$. The flow map and strain satisfy
    \begin{equation}
        \widetilde F_{\tau_0}^{\tau}=F_{t_0}^{\theta(\tau)},
        \qquad
        \widetilde{\mathsfbi{S}}(\boldsymbol{x},\tau)
        =\theta'(\tau)\mathsfbi{S}(\boldsymbol{x},\theta(\tau)).
    \end{equation}
Positive scaling preserves negative definiteness in (i). The flow-map identity preserves the principal stretches at each corresponding time for (ii) and (iii), and the endpoint volume ratio for (iv).

\subsection{A trajectory-dependent clock}
For a steady velocity $\boldsymbol{u}$, take a smooth positive function $a(\boldsymbol{x})$ and set $dt/d\tau=a(\boldsymbol{x})$ along each trajectory. The resulting velocity $\widetilde{\boldsymbol{u}}=a\boldsymbol{u}$ preserves the oriented paths, wherever both parametrizations exist. This time reparametrization is standard in dynamical systems \citep[Eq.~(2)]{MotterGelfert2009}. Its strain and divergence are
    \begin{align}
        \widetilde{\mathsfbi{S}} &=
        a\mathsfbi{S}+\tfrac12
        \bigl(\boldsymbol{u}\nabla a+(\nabla a)\boldsymbol{u}\bigr),\\
        \nabla\cdot\widetilde{\boldsymbol{u}} &=
        a\nabla\cdot\boldsymbol{u}+\boldsymbol{u}\cdot\nabla a.
    \end{align}
Here juxtaposition of vectors denotes their dyadic product. Equal values of $\tau$ on neighboring trajectories generally correspond to different values of $t$, so the common-clock flow-map identity does not apply.

If the steady velocity is divergence-free, as for a planar Hamiltonian flow, the divergence of $a\boldsymbol{u}$ along a rescaled trajectory $\boldsymbol{x}(\tau)$ equals $d\log a(\boldsymbol{x}(\tau))/d\tau$. Its volume ratio is therefore
    \begin{equation}
        \widetilde J_{\tau_0}^{\tau}
        =\frac{a(\boldsymbol{x}(\tau))}{a(\boldsymbol{x}(\tau_0))}.
    \end{equation}
Thus (iv) holds when the final value of $a$ is below its release value, although the original flow preserves volume. If $a\boldsymbol{u}$ is the physical velocity, this volume loss amplifies the density of a conserved tracer. If $\tau$ serves only to label points along the original trajectories, the ratio compares positions at equal readings of the new clock and does not give the volume ratio at a common physical time in the original flow. Finite-time amplification for the rescaled flow alone does not establish asymptotic attraction.

A positive rescaling also preserves the direction in which each path crosses a fixed layer base. It can change the time of a downward crossing and the instantaneous flux through the base. The horizontal area contraction diagnosed by negative horizontal divergence therefore leaves drainage across the base undetermined.

\bibliographystyle{jfm}
\bibliography{cluster}
\end{document}